\documentclass[aps,pra,twocolumn,superscriptaddress,longbibliography]{revtex4-2}
\usepackage{xcolor}

\usepackage[T1]{fontenc}
\usepackage[utf8]{inputenc}
\usepackage{amsmath,amssymb,bm}
\usepackage{mathtools}
\usepackage{graphicx}
\usepackage{booktabs}
\usepackage{siunitx}
\usepackage{xcolor}
\usepackage{hyperref}
\hypersetup{colorlinks=true,citecolor=blue,linkcolor=blue,urlcolor=blue}

\newcommand{\dd}{\mathrm{d}}
\newcommand{\ii}{\mathrm{i}}
\newcommand{\ee}{\mathrm{e}}
\newcommand{\keff}{k}
\newcommand{\neff}{n_{\mathrm{eff}}}

\newcommand{\gv}{\mathbf G}
\newcommand{\kv}{\mathbf k}
\newcommand{\eps}{\varepsilon}

\newcommand{\Deltam}{\Delta}

\begin{document}

\title{Bragg-like periodically structured gratings for angular filtering in diffraction}

\author{Lucciano A. Letelier}
\email{lucciano.letelier@ftmc.lt}
\affiliation{Center for Physical Sciences and Technology (FTMC), Savanoriu Ave. 231, LT-02300 Vilnius, Lithuania}

\author{Simas Melnikas}
\affiliation{Center for Physical Sciences and Technology (FTMC), Savanoriu Ave. 231, LT-02300 Vilnius, Lithuania}

\author{Julianija Nikitina}
\affiliation{Center for Physical Sciences and Technology (FTMC), Savanoriu Ave. 231, LT-02300 Vilnius, Lithuania}

\author{Shih-Hui Gilbert Chang}
\affiliation{Department of Photonics, National Cheng Kung University, Tainan 70101, Taiwan}

\author{Chia-Yuan Chang}
\affiliation{Department of Mechanical Engineering, National Cheng Kung University, Tainan 70101, Taiwan}

\author{Lina Grineviciute}
\email{lina.grineviciute@ftmc.lt}
\affiliation{Center for Physical Sciences and Technology (FTMC), Savanoriu Ave. 231, LT-02300 Vilnius, Lithuania}

\author{Kestutis Staliunas}
\affiliation{ICREA, Passeig Lluis Companys 23, 08010 Barcelona, Spain}
\affiliation{Universitat Politecnica de Catalunya, Departament de Fisica, Rambla Sant Nebridi 22, 08222 Terrassa, Barcelona, Spain}

\begin{abstract}
We demonstrate a corrugated dielectric multilayer grating for spatial filtering of angular back-diffraction components directly in a diffracted beam. The transverse modulation profile and longitudinal Bragg stack form a two-dimensional reciprocal lattice with a Bragg-Littrow operating point. A reciprocal-space model and four-wave coupled-mode approximation identify the Bragg back-reflected, Littrow back-diffracted, and forward-diffracted channels, which strongly depend on the incidence angle. We engineer and fabricate the structure, measure its profiles, and optimize it by FDTD simulations. The measurements show strong angular-spectral redistribution near the predicted resonance, enabling angular filtering in back-diffraction in a  compact configuration.
\end{abstract}


\maketitle

\section{Introduction}

Angular filtering is a standard route to improving the spatial quality of optical beams. In conventional resonators or beam-cleaning stages it is usually implemented by placing an aperture in a Fourier plane. This method is robust, but it is poorly suited to compact optical components, monolithic laser cavities, microchip lasers, and diffractive elements in which there is no physical access to the far-field plane. Periodic optical structures offer an integrated alternative: off-axis angular components can be resonantly diffracted or reflected by a suitably chosen two-dimensional lattice, while the desired angular components remain nearly unaffected \cite{Staliunas2009Chirped,Staliunas2009GainLoss,Colak2010,Maigyte2015,Serebryannikov2014,Serebryannikov2016,Joannopoulos2008}.

Spatial filtering by photonic crystals and related periodic dielectric structures has been developed for free-space beams, lasers, and nanostructured multilayer coatings \cite{Tang2007,Yablonovitch1987,John1987,Purlys2013,Gailevicius2016,Gawali2019,Gailevicius2019,Grineviciute2021AOM,Grineviciute2021APL,Plukys2025}. However, these schemes mainly act on the transmitted or reflected zeroth-order beam, while angular filtering directly in a diffracted order remains less explored. Conventional one-dimensional gratings only shift the incident angular spectrum into different diffraction orders, without improving its angular selectivity. {Recent Littrow and multilayer dielectric diffraction devices have achieved high efficiency, broadband response, polarization-independent operation, spectral beam combining, metasurface diffraction, and retroreflection control \cite{Cho2022,Zutautas2024,Gupta2025,Li2025MLDG,Zhu2025Nanophotonics,Bezus2025}, but are not principally designed for angular filtering.}

{
Earlier works on corrugated multilayer spatial filters
\cite{Grineviciute2019ASS,Grineviciute2021AOM}
mainly select angular components through the zeroth-order
transmitted or reflected beam. Here, the useful output
is the back-diffracted first order, into which the coupled
Bragg-Littrow response redirects selected angular and
spectral components. Diffraction also separates wavelength
components into different propagation directions.
The present study separately measures the four outgoing
channels under laser illumination and examines how the
evolving deposition geometry modifies the dielectric
Fourier spectrum and the coupling between diffraction
orders. These measurements connect the filtering response
to the redistribution of power among channels. Angular
widths describing different output observables are not
directly interchangeable.}

\begin{figure}
    \centering
\includegraphics[width=0.5\textwidth]{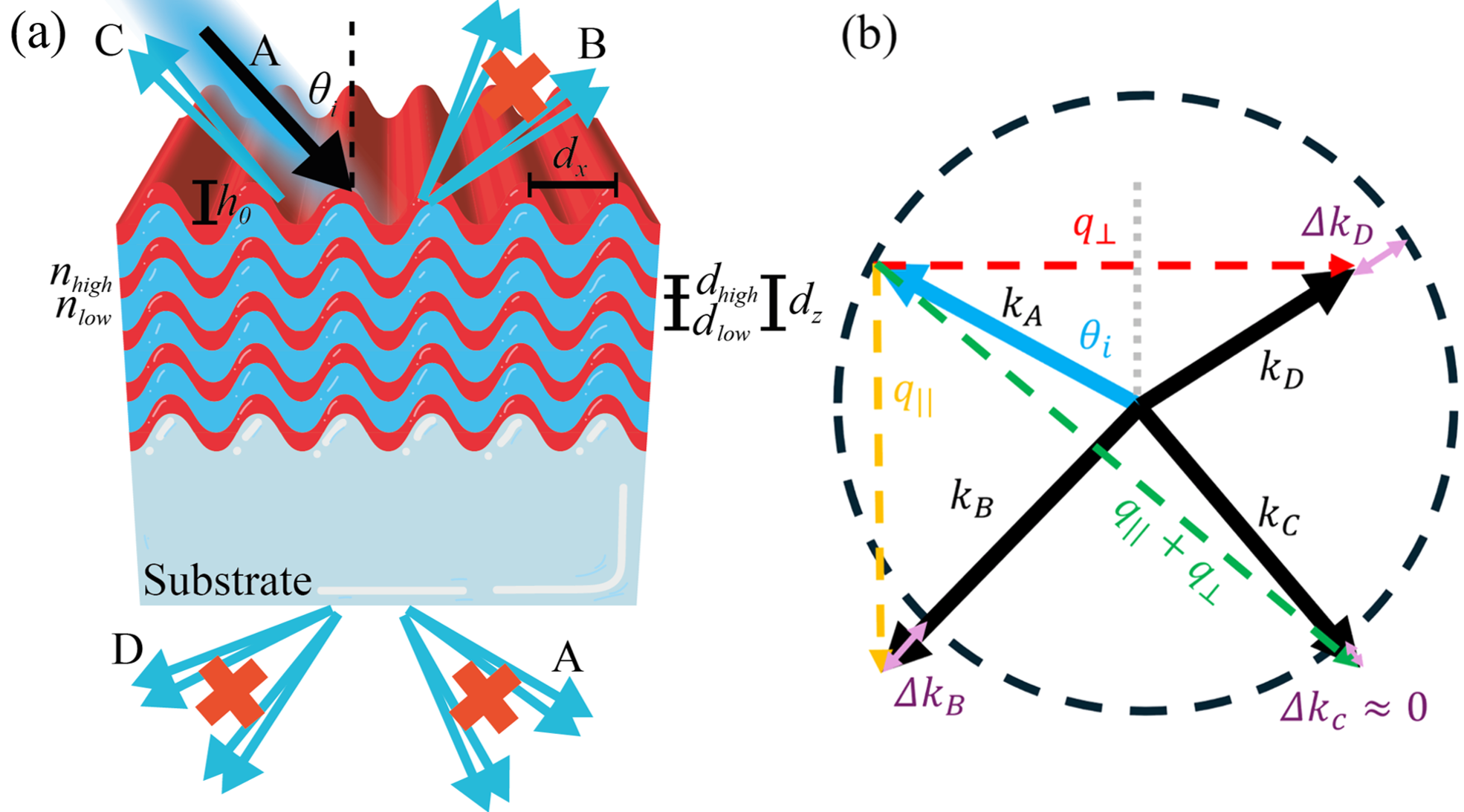}

\caption{
(a) Corrugated multilayer coating on a glass substrate with transverse
period $d_x$ and multilayer period $d_z$. Selected angular components
of the incident beam are redistributed into diffracted orders.
(b) Reciprocal-space construction showing coupling of the incident
wave $A$ to the Bragg-reflected ($B$), back-diffracted Littrow ($C$),
and forward-diffracted ($D$) waves. Mismatch vectors indicate
deviations from exact resonance.
}
\label{fig:scheme}
\end{figure}

Here, we use a conformally deposited corrugated multilayer in which substrate modulation is replicated through the stack, forming an effective two-dimensional dielectric lattice. The transverse corrugation defines a reciprocal vector along x, while alternating high- and low-index layers define a vector along z (Fig. ~\ref{fig:scheme}). We focus on the regime where ordinary Bragg reflection and Littrow-like back diffraction are simultaneously near resonance. The Littrow condition corresponds to retro-diffraction into the incident direction, while the combined Bragg–Littrow interaction selectively redirects angular and spectral components.

The aim of this paper is to describe the reciprocal-space resonances, derive a four-wave model and relevant Fourier selection rules, and compare these predictions with full-vector FDTD simulations and measurements of fabricated $Nb_2O_5/SiO_2$ multilayers.

\section{Geometry and reciprocal-space resonances}

We use $x$ for the transverse grating direction and $z$ for the multilayer normal. The two fundamental reciprocal lattice vectors are
\begin{equation}
q_x=\frac{2\pi}{d_x}, \qquad q_z=\frac{2\pi}{d_z},
\label{eq:qdefs}
\end{equation}
where $d_x$ is the transverse grating period and $d_z$ is the multilayer period. The effective in-plane wave number is $\keff=\neff k_0$, with $k_0=2\pi/\lambda$. The internal incidence angle $\theta$ is measured from the $z$ axis, so that
\begin{equation}
\kv_A=\keff(\sin\theta,\cos\theta).
\label{eq:kA}
\end{equation}
{ Here $\theta$ is the internal angle measured from the multilayer normal; the external angle $\theta_i$ in air satisfies $\sin\theta_i = n_{\mathrm{eff}}\sin\theta$ when a single effective phase index is adequate.}

A reciprocal lattice vector \cite{Ewald1921,Ewald1969,Petit1980} is written as
\begin{equation}
\gv_{m_x,m_z}=m_x q_x\hat{\mathbf x}+m_z q_z\hat{\mathbf z},
\end{equation}
with integer $(m_x,m_z)$. We define the scattered wavevector by
\begin{equation}
k_{m_x,m_z}=k_A-G_{m_x,m_z}.
\label{eq:km}
\end{equation}
This convention fixes the signs in all resonance formulas. The four waves retained in the minimal model are (Fig.\ref{fig:scheme}(b))
\begin{equation}
A=(0,0),\quad B=(0,1),\quad C=(1,1),\quad D=(1,0).
\label{eq:fourwaves}
\end{equation}
Here $B$ is the ordinary Bragg-reflected wave, $C$ is the back-diffracted Littrow channel, and $D$ is the forward-diffracted channel. The terminology ``Laue'' for $D$ is useful as a geometric label, but in the translated multilayer considered below the direct $(1,0)$ Fourier coefficient vanishes.

The scalar phase mismatch of order $(m_x,m_z)$ is
\begin{equation}
\Deltam_{m_x,m_z}=|\kv_A-\gv_{m_x,m_z}|^2-|\kv_A|^2
=G_{m_x,m_z}^2-2\kv_A\cdot\gv_{m_x,m_z}.
\label{eq:mismatch}
\end{equation}
Exact resonance requires $\Deltam_{m_x,m_z}=0$. Solving this condition for wavelength gives

\begin{equation}
\lambda_{m_x,m_z}=\frac{2d_xd_z n_{eff}\left(m_xd_z\sin\theta+m_zd_x\cos\theta\right)}{m_x^2d_z^2+m_z^2d_x^2}.
\label{eq:lambda_general_alt}
\end{equation}
Eq. ~\eqref{eq:lambda_general_alt} is the central resonance condition, $\theta$ is always measured from the stack normal.

The simultaneous crossing of the $(0,1)$, $(1,0)$, and $(1,1)$ resonance curves occurs when
\begin{equation}
\tan\theta_t=\frac{d_z}{d_x},\qquad
\lambda_t=\frac{2\neff d_xd_z}{\sqrt{d_x^2+d_z^2}}.
\label{eq:triple}
\end{equation}
For $d_x=\SI{625}{nm}$ and $d_z=\SI{189}{nm}$ one obtains $\theta_t=16.83^\circ$ internally. If the phase-matching index is $\neff\approx1.75$, Eq.~\eqref{eq:triple} gives $\lambda_t\approx\SI{633}{nm}$ and $\theta_i\approx30.4^\circ$. If instead one uses $\neff\approx1.83$, the same geometry gives $\lambda_t\approx\SI{662}{nm}$ and $\theta_i\approx32.0^\circ$. {These curves serve as scalar phase-matching guides; they are not substitutes for the full electromagnetic eigenproblem.}

{At fixed $d_x,d_z$, the triple-point wavelength is proportional to the effective phase index. For the geometry above, $\partial\ln\lambda_t/\partial\ln d_z \approx 0.916$ and $\partial\ln\lambda_t/\partial\ln d_x \approx0.084$. For this geometry, a $\SI{1}{nm}$ increase in $d_x$
decreases the internal triple-point angle by approximately
$0.0254^\circ$, whereas a $\SI{1}{nm}$ increase in $d_z$
increases it by approximately $0.0840^\circ$. These derivatives locate the resonance crossing, not the finite-stack angular full width at half maximum (FWHM).}

\section{Four-wave coupled-mode model}

The derivation starts from the scalar Helmholtz equation and the four-plane-wave expansion given in Appendix~\ref{app:cmt_derivation}. Keeping first $z$ derivatives and collecting equal phase factors gives a phase-explicit coupled-wave system \cite{Kogelnik1969,SOLYMAR1977199,BYKOV2023101167,Izhaky1998}. The residual phase factors are then absorbed into the detunings.

{A crucial point is that the raw field-envelope amplitudes are not power normalized: the counterpropagating channels have different, signed longitudinal fluxes. We therefore define, for propagating channels,
\begin{equation}
b_j=\sqrt{\frac{|k_{jz}|}{k_{Az}}}\,a_je^{-\mathrm{i}\beta_jz},
\qquad
\mathbf b=(b_A,b_B,b_C,b_D)^T,
\end{equation}
where $k_{Az}>0$. The flux-consistent stationary model is
\begin{equation}
\ii\frac{\dd\mathbf b}{\dd z}=\mathcal H\mathbf b,
\qquad
\mathcal H=SK,
\qquad
S=\operatorname{diag}(1,-1,-1,1).
\label{eq:cmt}
\end{equation}
For a lossless, real dielectric function, $K=K^\dagger$ is Hermitian. An explicit four-channel coupling graph is
\begin{equation}
K=
\begin{pmatrix}
\delta_A & \kappa_B & \kappa_L & \kappa_D\\
\kappa_B^* & \delta_B & \kappa_D & \kappa_L\\
\kappa_L^* & \kappa_D^* & \delta_C & \kappa_B\\
\kappa_D^* & \kappa_L^* & \kappa_B^* & \delta_D
\end{pmatrix}.
\label{eq:Hmatrix_general}
\end{equation}
The diagonal detunings are real in the propagating-channel approximation,
\begin{equation}
\delta_j=K_{jj}\in\mathbb R,
\label{eq:detuning}
\end{equation}
and are determined by the phase mismatches derived in Appendix~\ref{app:cmt_derivation}, up to a common phase shift. The corresponding off-diagonal coefficients are of the form
\begin{equation}
K_{j\ell}
=
-\frac{k_0^2\eps_{j-\ell}}
{2\sqrt{|k_{jz}k_{\ell z}|}},
\qquad j\neq\ell,
\label{eq:kappa_general}
\end{equation}
with Fourier and amplitude conventions applied consistently to both coupling directions. The raw-envelope denominator $k_{jz}$ must not be combined with arbitrary Hermitian-conjugate matrix pairs. Instead,
$\mathcal H^\dagger S=S\mathcal H$, giving the conserved longitudinal flux
\begin{equation}
J=\mathbf b^\dagger S\mathbf b
=|b_A|^2-|b_B|^2-|b_C|^2+|b_D|^2.
\label{eq:flux}
\end{equation}

For the translated binary multilayer considered in Sec.~\ref{sec:fourier}, the direct $(1,0)$ coefficient vanishes, so $\kappa_D=0$. This matrix is the minimal graph of the Bragg-Littrow angular filter. The $D$ wave is not produced by a direct Laue grating harmonic; it can nevertheless appear through cascaded paths $A\to B\to D$ and $A\to C\to D$.

For a finite structure occupying $0\leq z\leq L$, the physical two-sided scattering conditions are
\begin{equation}
b_A(0)=1,\qquad b_D(0)=0,
\qquad b_B(L)=b_C(L)=0.
\label{eq:cmt_boundary}
\end{equation}
The outputs are
\begin{equation}
\begin{aligned}
T_0&=|b_A(L)|^2,
&
R_0&=|b_B(0)|^2,\\
\eta_{R,+1}&=|b_C(0)|^2,
&
\eta_{T,+1}&=|b_D(L)|^2.
\end{aligned}
\label{eq:cmt_outputs}
\end{equation}
Flux conservation then implies
\begin{equation}
T_0+R_0+\eta_{R,+1}+\eta_{T,+1}=1
\label{eq:cmt_conservation}
\end{equation}
for a lossless truncation with four propagating channels. No division of the four outputs by their numerical sum is used.

The physical propagation operator $\mathcal H=SK$ is not an ordinary Hermitian all-forward Hamiltonian. At the ideal triple point, with zero detunings, real $\kappa_B,\kappa_L$, and $\kappa_D=0$, its eigenvalues are
\begin{equation}
\mu_+=\pm\ii(\kappa_B+\kappa_L),
\qquad
\mu_-=\pm\ii(\kappa_B-\kappa_L).
\label{eq:eigenvalues}
\end{equation}
These imaginary spatial eigenvalues express Bragg-type exponential exchange of counterpropagating waves rather than four purely oscillatory eigenchannels. The illustrative calculation in Fig.~\ref{fig:cmt} uses the two-sided scattering conditions of Eq.~\eqref{eq:cmt_boundary}.

As an independent check, the transfer-matrix algorithm gives $(T_0,R_0,\eta_{R,+1},\eta_{T,+1})=(0.772,0.203,0.020,0.005)$
for $\kappa_B=0.25\,\mu\mathrm{m}^{-1}$,
$\kappa_L=0.09\,\mu\mathrm{m}^{-1}$,
$\kappa_D=0 \mu\mathrm{m}^{-1}$, $L=2.0\,\mu\mathrm{m}$, and zero detunings. The outputs sum to one within numerical precision.

\begin{figure}[t]
\centering
\includegraphics[width=\linewidth]{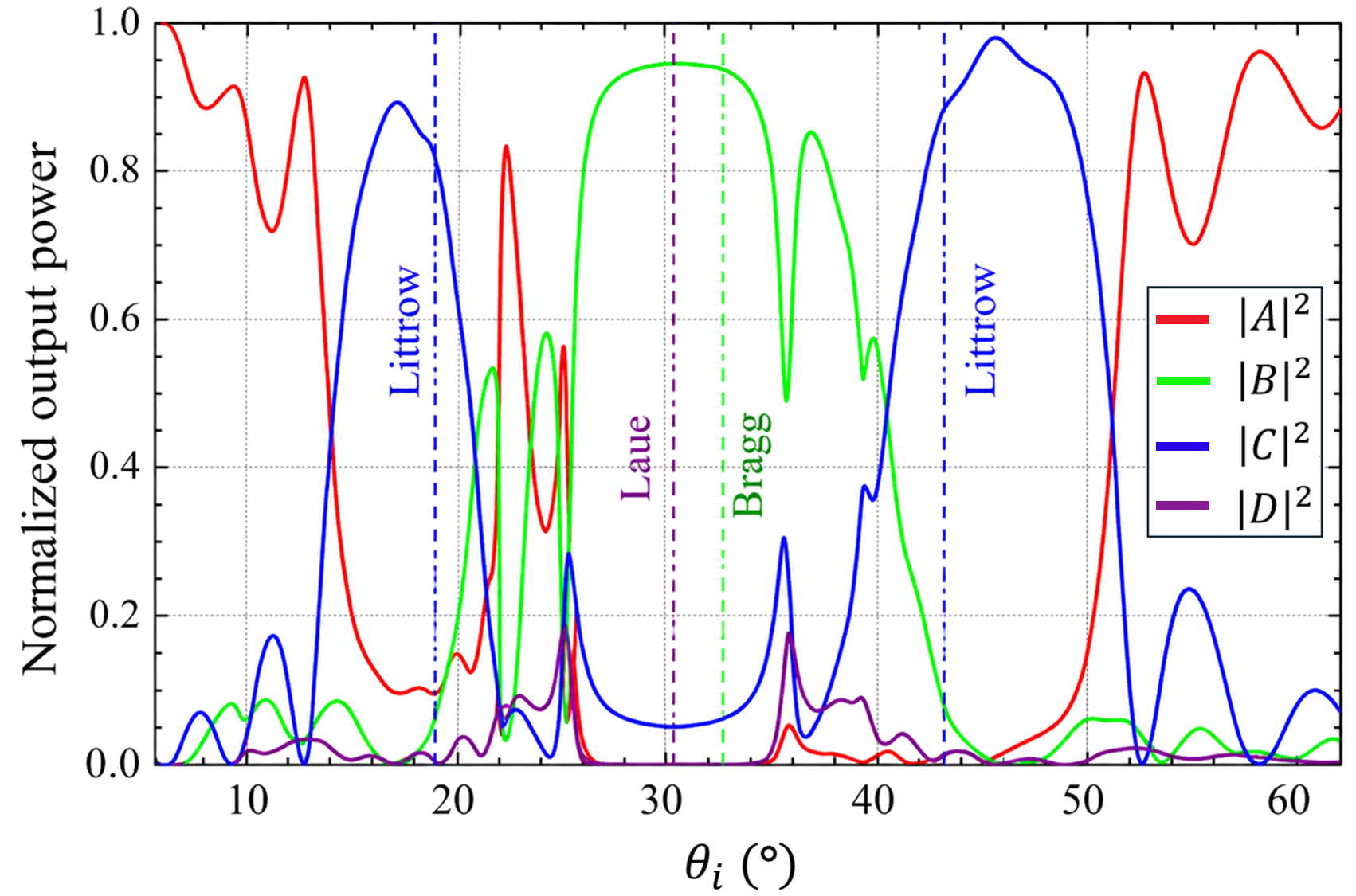}
\caption{Flux-conserving illustrative four-wave calculation for the four outgoing channels. Parameters (not a fit to the experimental curves): $d_x=625\,\mathrm{nm}$, $d_z=189\,\mathrm{nm}$, $n_{\mathrm{eff}}=1.80$, $\lambda=648\,\mathrm{nm}$, $L=2.0\,\mu\mathrm{m}$, $\kappa_B=0.43\,\mu\mathrm{m}^{-1}$, $\kappa_L=0.20\,\mu\mathrm{m}^{-1}$, and $\kappa_D=0$. Two-sided boundary conditions are $b_A(0)=1$, $b_D(0)=0$, and $b_B(L)=b_C(L)=0$. All channels are normalized to incoming longitudinal flux; their sum is unity to numerical precision. The vertical dashed lines identify the labeled Bragg,
Littrow, and Laue resonance conditions.}
\label{fig:cmt}
\end{figure}
Figure~\ref{fig:cmt} illustrates the interplay between Bragg and Littrow resonances and the resulting power redistribution among the four diffraction channels. The wavelength is detuned from the triple point to separate the resonance branches; the two labeled
Littrow-channel resonances correspond to distinct angular solutions of the $(1,1)$ phase-matching condition. The parameters are representative of the fabricated structure, but the calculation is not a quantitative
fit to experiment. Since the effective coupling coefficients depend on the detailed dielectric Fourier spectrum, they cannot be determined accurately from the available SEM images alone. Quantitative comparisons
with the finite experimental structure are therefore based on FDTD simulations.
}
\section{Fourier coefficients of the fabricated profile}
\label{sec:fourier}

The fabricated profile is not a perfect sinusoid. SEM images show rounded crests, flatter valleys, and progressive smoothing during conformal deposition. A more appropriate analytical approximation is a binary dielectric stack translated by a measured height function $h(x)$,
\begin{equation}
\eps(x,z)=\eps_L+(\eps_H-\eps_L)S[z-h(x)],
\label{eq:eps_translated}
\end{equation}
where $S(u)$ is periodic with period $d_z$ and equals one inside the Nb$_2$O$_5$ part of the period and zero inside the SiO$_2$ part. The Fourier coefficient factorizes as \cite{Li:95,Li1996,LeThomas2007}
\begin{equation}
\eps_{m_x,m_z}=(\eps_H-\eps_L)Z_{m_z}H_{m_x,m_z},
\label{eq:eps_factored}
\end{equation}
where
\begin{equation}
Z_m=\frac{1}{d_z}\int_0^{d_z}S(z)\ee^{-\ii m q_z z}\dd z,
\label{eq:Zdef}
\end{equation}
for the vertical binary stack, and
\begin{equation}
H_{m_x,m_z}=\frac{1}{d_x}\int_0^{d_x}\exp[-\ii m_x q_xx-\ii m_zq_z h(x)]\dd x
\label{eq:Hdef}
\end{equation}
for the lateral translation. If $f=d_H/d_z$ is the high-index filling fraction, then for $m\ne0$
\begin{equation}
|Z_m|=\left|\frac{\sin(\pi m f)}{\pi m}\right|,
\label{eq:Zbinary}
\end{equation}
while $Z_0=f$, this factorization gives a strict selection rule. For $m_z=0$ and $m_x\ne0$, Eq.~\eqref{eq:Hdef} becomes the average of $\exp(-\ii m_xq_xx)$ over one period, hence $H_{m_x,0}=0$. Therefore
\begin{equation}
\eps_{1,0}=0,
\label{eq:laue_zero}
\end{equation}
for any structure that is only a vertical translation of a one-dimensional binary multilayer. This is the origin of the vanishing direct Laue coupling in Eq.~\eqref{eq:Hmatrix_general}. Real samples may have small residual $(1,0)$ content if deposition creates lateral filling-factor variations, overhangs, voids, or nonconformal layer widths, but such effects are outside the minimal translated-stack model \cite{Novikov}.
\begin{table*}[t]
\centering
\caption{Scalar Fourier amplitudes for ideal profiles and
the estimated finite numerical profile. Entries give
$|\widetilde{\varepsilon}_{p,m}|$, with ratios relative
to the Bragg coefficient in parentheses.}
\label{tab:fourier}
\begin{tabular}{lcccc}
\hline
Profile &
Bragg $(0,1)$ &
Littrow $(1,1)$ &
Laue $(1,0)$ &
Higher $(2,1)$\\
\hline
Rectangular binary
& 0.975 (1.000)
& 0.115 (0.118)
& 0
& 0\\
Sinusoidal
& 0.347 (1.000)
& 0.209 (0.602)
& 0
& 0.472 (1.360)\\
Semi-sinusoidal ($\alpha=0^\circ$)
& 0.589 (1.000)
& 0.214 (0.363)
& 0
& 0.209 (0.355)\\
Estimated numerical profile ($\alpha=6.7^\circ$)
& 0.291 (1.000)
& 0.183 (0.627)
& 0.013 (0.0454)
& 0.349 (1.198)\\
\hline
\end{tabular}
\end{table*}
For numerical estimates we use $n_H=2.32$, $n_L=1.46$, $d_H=
\SI{77}{nm}$, $d_z=\SI{189}{nm}$, $d_x=\SI{625}{nm}$, and
$h_0=\SI{200}{nm}$. To make the role of the relief shape explicit, we
compare three lateral translations of the same vertical binary multilayer.
The first is an ideal rectangular, or ``binary'', relief with 50\% lateral
fill factor,
\begin{equation}
 h_{\rm bin}(x)=\begin{cases}
 h_0, & |x-d_x/2|<d_x/4,\\
 0, & \mathrm{otherwise}.
 \end{cases}
\label{eq:binary_profile}
\end{equation}
The second is an ideal sinusoidal translation,
\begin{equation}
 h_{\rm sin}(x)=\frac{h_0}{2}\left[1+\cos(q_xx)\right],
\label{eq:sin_profile_main}
\end{equation}
and the third is the SEM-motivated half-sinusoidal profile,
\begin{equation}
 h_{\rm exp}(x,z)=\begin{cases}
 \dfrac{h_0}{2}\left[1+\cos\left(\dfrac{2\pi(x-d_x/2)}{w(z)}\right)\right],\\
  \quad \text{when} \quad |x-d_x/2|<w/2,\\[6pt]
 0\quad,\qquad \mathrm{otherwise},
 \end{cases}
\label{eq:half_sine_profile}
\end{equation}
{with $w=0.62d_x+2z \tan\alpha$,  representing progressive
lateral widening ($\alpha\approx 6.7^\circ$). The corrugation amplitude decreases during deposition, partly because adjacent lobes begin to overlap once $w(z)$ exceeds $d_x$, and partly because of conformal smoothing.
Because $h_{\exp}(x,z)$ depends explicitly on $z$, the SEM-inspired geometry is not a simple translated periodic stack. The factorized expression and strict zero-Laue selection rule in Eq.(\ref{eq:laue_zero})therefore cannot be imposed on its complete Fourier spectrum. Instead we project the entire dielectric distribution over the selected finite structural window,
\begin{equation}
\widetilde{\varepsilon}_{p,m}
=
\frac{1}{d_xL}
\int_0^{d_x}\int_0^L
\left[\varepsilon(x,z)-\bar{\varepsilon}\right]
e^{-\mathrm{i}(pq_xx+mq_zz)}
\,\mathrm{d}z\,\mathrm{d}x.
\end{equation}
The integral was evaluated by a discrete sum over a
uniform cell-centered grid with
$\Delta x=\Delta z=\SI{1}{nm}$, using
$\varepsilon_{u,v}=n_{u,v}^2$:
\begin{equation}
\widetilde{\varepsilon}_{p,m}
\approx
\frac{\Delta x\Delta z}{d_xL}
\sum_{u,v}
\left[\varepsilon_{u,v}-\bar{\varepsilon}\right]
e^{-\mathrm{i}(pq_xx_u+mq_zz_v)}.
\end{equation}
Here, $\bar{\varepsilon}$ is the mean permittivity
over the integration window, which spans one transverse
period, $d_x=\SI{625}{nm}$, and a vertical interval
$L=\SI{1967}{nm}$ measured between corresponding peaks
of the substrate-coating and coating-air interfaces.
The vertical coordinate is referenced to the lower peak.
Substrate and air regions within this rectangular window
are included. The resulting magnitudes are summarized
in Table~\ref{tab:fourier}.}

For $n_H=2.32$ and $n_L=1.46$, the dielectric contrast
is $\Delta\varepsilon\approx3.25$. With $d_H=\SI{77}{nm}$
and $d_z=\SI{189}{nm}$, the reference binary-stack
coefficient is $|Z_1|\approx0.305$. The finite-window
projection of the estimated SEM-inspired profile yields
a weak nonzero $(1,0)$ component, allowing a weak direct
coupling $\kappa_D$. This contribution depends on the
interface evolution, finite termination, and integration
window and cannot be attributed exclusively to lateral
widening. The Littrow and higher-order Fourier components
may contribute to the spectral-angular substructure,
although their effects also depend on phase matching
and finite-stack interference.

\section{Numerical design}

{The numerical design starts from Eq.~\eqref{eq:triple}, which relates the transverse period, multilayer period, and target wavelength at the Bragg-Littrow operating point. The structure uses $d_x=\SI{625}{nm}$, $d_z=\SI{189}{nm}$, and a nominal corrugation parameter $h_0=\SI{200}{nm}$. In the documented numerical configuration, the individual layer thicknesses are $d_H=\SI{77}{nm}$ and $d_L=\SI{112}{nm}$, with refractive indices $n_H=2.32$, $n_L=1.46$, and substrate index $n_S=1.457$. The geometrical divergence parameter is $\alpha=6.7^\circ$.

Diffraction efficiencies were calculated using full-vector FDTD simulations in Ansys Lumerical \cite{Taflove2005}. The two-dimensional model contains one transverse grating period, with Bloch boundary conditions along the grating direction and PML boundaries along the surface-normal direction. Oblique broadband illumination was implemented using BFAST. Simulations and experiments use S polarization. The simulation settings, diffraction-order normalization, and mesh-convergence assessment are provided in Appendix~\ref{app:fdtd_convergence}.}

\begin{figure*}[!t]
\centering
\includegraphics[width=0.9\textwidth]{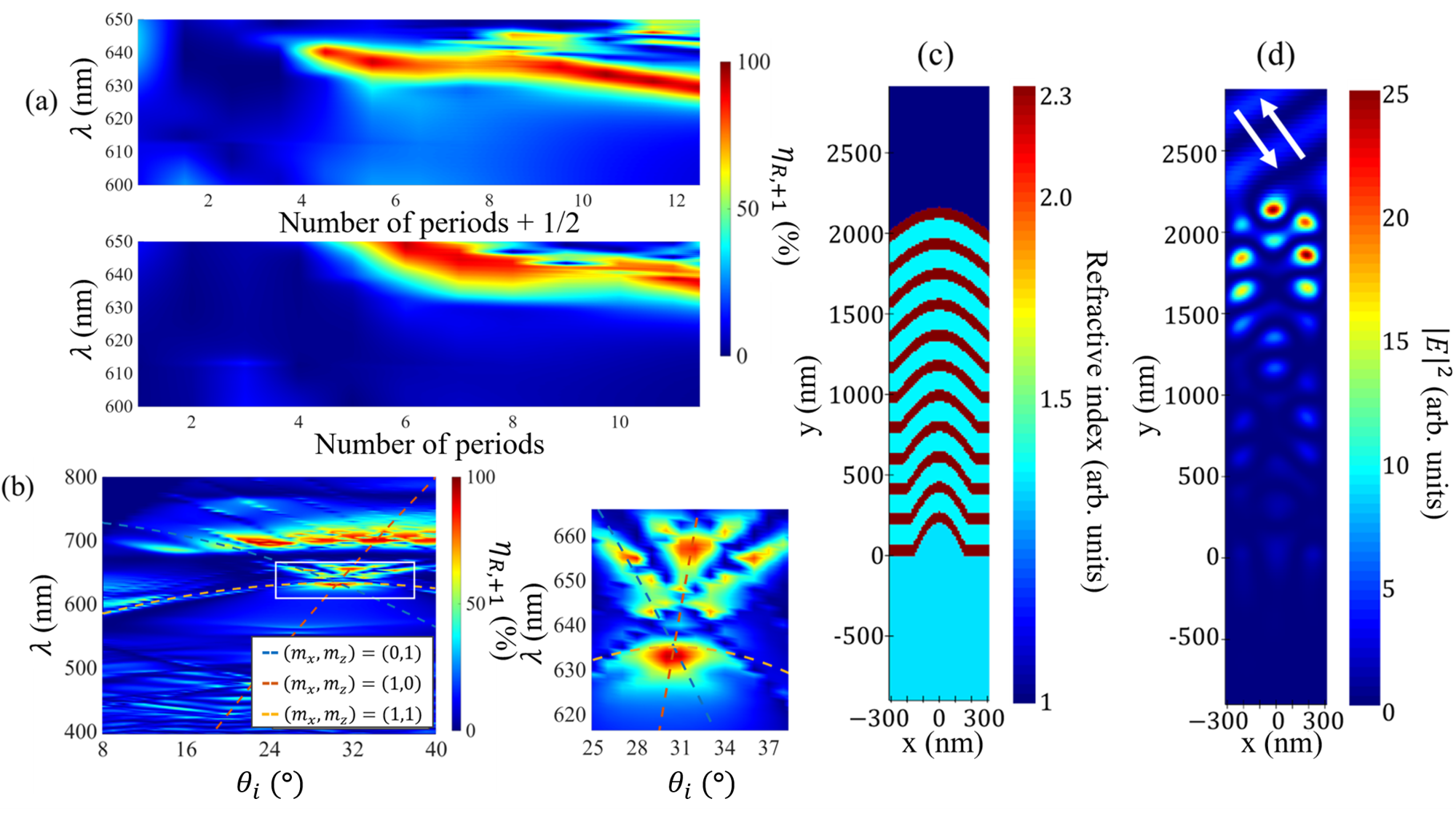}
\caption{FDTD design of the corrugated multilayer grating.
(a) Diffraction-efficiency spectra for different stack thicknesses
and full-period and half-period terminations.
(b) Angular-spectral diffraction-efficiency map for 21-layer structure design with scalar
resonance curves from Eq.~\eqref{eq:lambda_general_alt}.
(c) Refractive-index distribution of the modeled unit cell.
(d) Representative electric-field intensity distribution,
$|E|^2$, at a high-efficiency operating point.
}
\label{fig:fdtd}
\end{figure*}

The modeled geometry incorporates the non-sinusoidal
corrugation and the lateral evolution of
the deposited interfaces. {Two 9-layer samples were fabricated for geometrical characterization. One was sectioned for cross-sectional
SEM analysis, and the measured geometrical evolution
was extrapolated to design the final 21-layer device.
The model was based on cross-sectional SEM characterization
of one 9-layer sample and extrapolated to the final
21-layer device. Here, a layer denotes one individual
deposited film, whereas one longitudinal period denotes
one high-index/low-index bilayer. The final structure
contains ten bilayers and one additional high-index layer.
Since only one 21-layer device was optically characterized,
reproducibility between independently fabricated devices
was not evaluated.

The diffraction efficiencies are defined relative to incident power,
\begin{equation}
\eta_{R,m}=\frac{P_{R,m}}{P_{\mathrm{inc}}},
\qquad
\eta_{T,m}=\frac{P_{T,m}}{P_{\mathrm{inc}}},
\label{eq:fdtd_efficiencies}
\end{equation}
where $m$ denotes the diffraction order. The zeroth-order quantities are $R_0=\eta_{R,0}$ and $T_0=\eta_{T,0}$, while the useful back-diffracted output is $\eta_{R,+1}$. These quantities correspond to the outgoing flux-normalized channels of the four-wave model.

Figure~\ref{fig:fdtd}(a) shows the dependence of the diffraction spectrum on stack thickness and full-period or half-period termination. Figure~\ref{fig:fdtd}(b) presents the angular-spectral diffraction-efficiency map, together with the scalar resonance curves from Eq.~\eqref{eq:lambda_general_alt}. The analytical curves identify the region of resonant coupling, while the finite-stack FDTD solution determines the detailed peak positions, efficiencies, and widths. Figures~\ref{fig:fdtd}(c,d) show the refractive-index distribution and a representative electric-field intensity distribution at a high-efficiency operating point.}

The simulations show efficient back diffraction in selected regions of the coupled Bragg-Littrow response, including regions near the Bragg stop-band edges \cite{Ohtera2007}. Multiple Bragg-wave coupling provides a physical interpretation of these interacting resonances \cite{VanDerVriel2000}. Their finite-stack efficiencies and angular widths are determined numerically using the scattering boundary conditions, rather than inferred directly from the zero-detuning eigenvalues in Eq.~\eqref{eq:eigenvalues}.

{Sensitivity to film thickness was evaluated by comparing reflection and transmission maps with reference maps calculated at $d_H=\SI{77}{nm}$ and $d_L=\SI{112}{nm}$. The resulting correlation maps reveal a compensation band in which opposite thickness variations preserve a similar response. The interpretation of this compensation and the limitations associated with geometrical and material uncertainties are discussed in Appendix~\ref{app:fdtd_convergence}. A quantitative comparison of the simulated and measured resonance positions and widths is presented with the experimental results.
}
\section{Fabrication and optical characterization}

The optimized structures were fabricated on prepatterned fused-silica grating substrates using an ion-beam sputtering (IBS) process \cite{Smidt1990,Lee2002,Grineviciute2025Coatings}. The multilayer coating was deposited by periodically alternating Nb$_2$O$_5$ and SiO$_2$ targets to achieve a design period of $d_z=\SI{189}{nm}$. At \SI{633}{nm}, the refractive indices used in the design were approximately $n_H=2.32$ and $n_L=1.46$ \cite{Gao2012,Malitson1965,Tan1998}, corresponding to film physical thicknesses of $d_H=\SI{77}{nm}$ and $d_L=\SI{112}{nm}$.

Two 9-layer structure were fabricated and characterized by scanning electron microscopy (SEM) to determine the actual multilayer geometry and refine the numerical model. From scanning electron microscopy (SEM) measurements, the sidewall divergence angle was estimated to be $\alpha\approx6.7^\circ$. The final device consisted of 21 layers, with the geometrical features observed in the preliminary structure extrapolated to the full design.

\begin{figure*}[!htb]
\centering
\includegraphics[width=\textwidth]{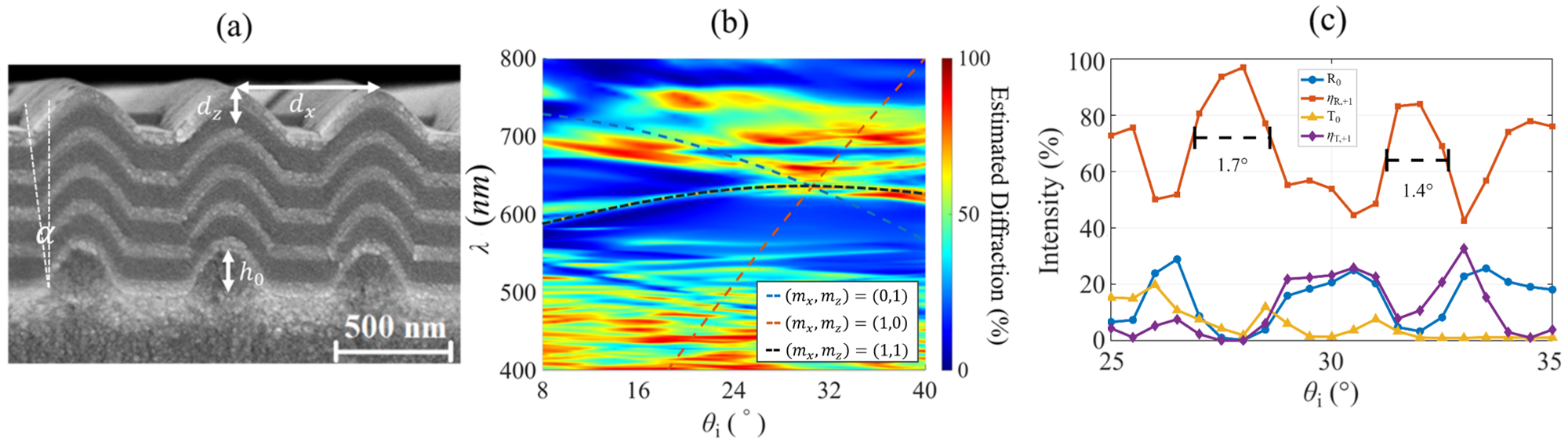}
\caption{Experimental characterization. (a) SEM image of a 9-layer corrugated multilayer structure, showing $d_x$, $d_z$, $\alpha$ and $h_0$. (b) Spectrometer-based Estimated Diffraction map for angle-wavelength domain. {(c) Angular response measured with a $665\pm\SI{5}{nm}$ laser source spectral bandwidth, showing redistribution among reflection $R_0$, transmission $T_0$, reflected diffraction $\eta_{R,+1}$, and transmitted diffraction $\eta_{T,+1}$ channels.}}
\label{fig:experiment}
\end{figure*}

Figure~\ref{fig:experiment}(a) shows a cross-sectional SEM
image of the 9-layer structure, revealing the corrugation
amplitude, multilayer period, and lateral period, together
with the non-sinusoidal interface profile.
{Figure~\ref{fig:experiment}(b) shows the angular-spectral
depletion of the collected zeroth-order transmission
and reflection,
\begin{equation}
D_{\mathrm{est}}=100\cdot(1-T_0-R_0),
\label{eq:estimated_diffraction}
\end{equation}
where $T_0$ and $R_0$ are power fractions normalized to
incident power. The map displays $D_{\mathrm{est}}$
in percent. This quantity includes power redistributed
into uncollected diffraction orders and may also contain
absorption and diffuse scattering; it is therefore
distinct from the individual reflected first-order
diffraction efficiency.}
{
\begin{figure*}[!t]
\centering
\includegraphics[width=\textwidth]{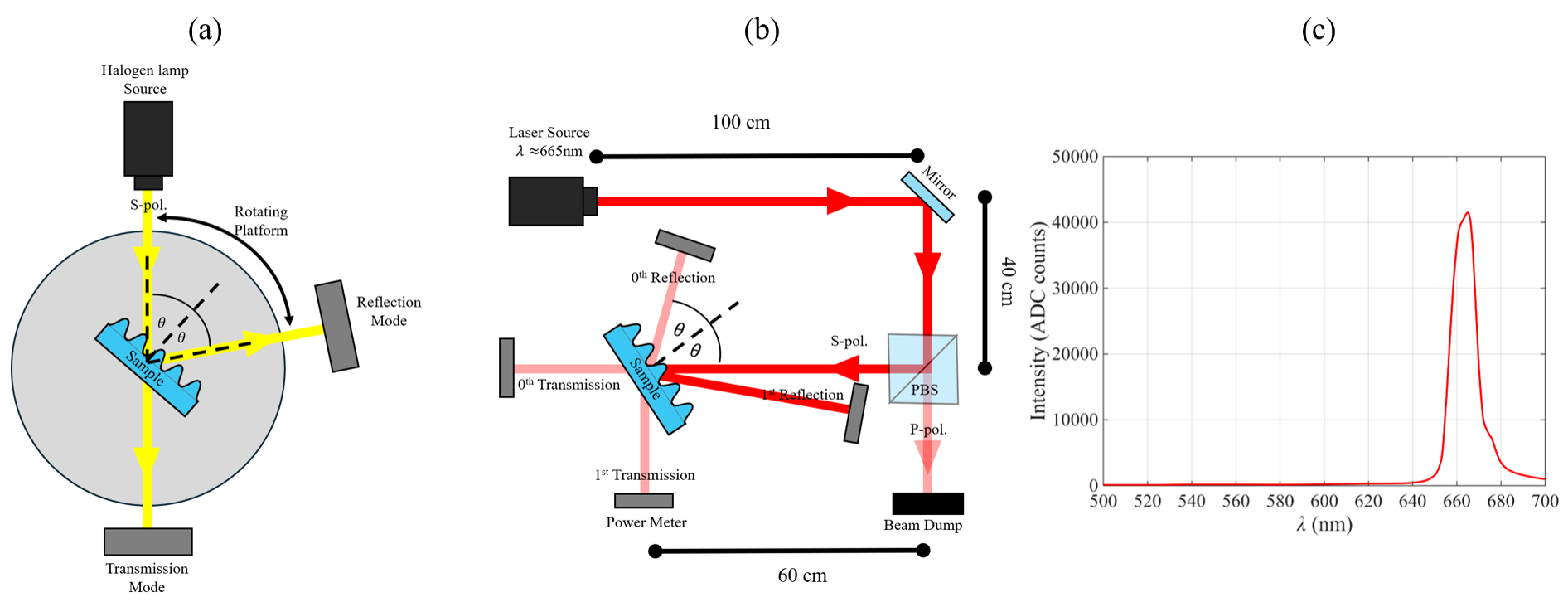}
{
\caption{Experimental configurations.
(a) Spectral transmittance and reflectance measurements
under S-polarized illumination.
(b) Laser setup for separate power measurements of the
zeroth and first reflected and transmitted diffraction
orders. A polarizing beam splitter (PBS) selects
S polarization, while the P-polarized component is
directed to a beam dump.
(c) Laser emission spectrum centered near $\SI{665}{nm}$.}}
\label{fig:experimental_setup}
\end{figure*}
Table~\ref{tab:resonance_comparison} compares the two
spectral-angular resonance islands in simulation and
experiment. The experimental and FDTD peaks occur at the same sampled
external incidence angles, with an angular sampling interval
of $0.5^\circ$ in both datasets. Angular widths were estimated by interpolation between the sampled points. Their relative
strengths and widths show differences. The experimental map observable,$D_{\mathrm{est}}$, may include absorption and diffuse scattering
and is therefore distinct from the simulated reflected
first-order diffraction efficiency.

\begin{table*}[t]
\centering
\caption{Comparison of the two islands associated with the
$(1,1)$ resonance, excluding lobes along other branches.
Experimental values represent $D_{\mathrm{est}}$; FDTD values
represent $\eta_{R,+1}$. Angles are external, with a
sampling interval of $0.5^\circ$ in both datasets.}
\label{tab:resonance_comparison}
\begin{tabular}{lccccc}
\hline
Resonance &
$\lambda_{\mathrm{peak}}$ (nm) &
$\theta_{i,\mathrm{peak}}$ ($^\circ$) &
Intensity (\%) &
Angular FWHM ($^\circ$) &
Spectral FWHM (nm)\\
\hline
Experimental 1 & 633.0 & 30.5 & 74.7 & 7.2 & 11.2\\
FDTD 1         & 633.0 & 30.5 & 99.4 & 7.1 & 8.7\\
Experimental 2 & 658.0 & 31.5 & 98.5 & 3.0 & 8.5\\
FDTD 2         & 656.0 & 31.5 & 87.0 & 3.8 & 10.2\\
\hline
\end{tabular}
\end{table*}
}

The experimental configurations are shown in
Fig.~\ref{fig:experimental_setup}. Spectral transmittance
and reflectance were measured under S-polarized
illumination using a halogen source and a rotating sample
platform. Individual diffraction orders were measured
separately using a laser centered near $\SI{665}{nm}$,
with S polarization selected by a polarizing beam splitter
and a power meter positioned along each outgoing beam.
The laser spectrum is shown in
Fig.~\ref{fig:experimental_setup}(c).

{
Spectral measurements were performed using a PHOTON RT spectrophotometer over 400 to 800 nm, with a wavelength sampling interval of $\SI{1}{nm}$, a slit width of $\SI{250}{\micro\metre}$, an estimated spectral resolution of $\SI{2}{nm}$, and 20 averages. Transmittance and
reflectance were compared at external incidence angles from $8^\circ$ to $60^\circ$ in $0.5^\circ$ increments. The instrument requires a minimum source-detector angular separation of $8^\circ$, preventing direct collection of the back-diffracted order at exact Littrow incidence.

For the laser measurements, the incident power was
$\SI{3.46}{mW}$, measured with a power meter at the sample
position before placing the sample. The outgoing channels
were measured separately and normalized to this reference.
The beam width was approximately
$\SI{3.4}{mm}\pm\SI{0.5}{mm}$, with an estimated divergence
of $\SI{0.6}{mrad}$. The external incidence angle was
scanned from $25^\circ$ to $35^\circ$ in $0.5^\circ$
increments, and the power meter was positioned along
each selected outgoing order. A small vertical tilt
of the sample separated the incident and back-diffracted
beams near Littrow incidence.
}
Figure~\ref{fig:experiment}(c) shows direct angular measurements of the four outgoing diffraction channels using S-polarized laser illumination centered near $\SI{665}{nm}$, with an approximate spectral range of 660 to 670 nm. The reflected first-order diffraction efficiency, normalized to incident power, reaches approximately $97\%$ near $28^\circ$ and $84\%$ near $31.5^\circ$. The corresponding angular widths at half prominence above the local background are approximately
$1.7^\circ$ and $1.4^\circ$, respectively. These widths describe the measured peak contrast above the background, rather than the FWHM of the absolute efficiency. They are approximate because the angular sampling interval was $0.5^\circ$; the finite source spectral range, beam divergence, and detector acceptance may also affect the profiles. Repeated scans and fitting uncertainties
were not available. The two angular maxima are consistent with a wavelength slice intersecting different branches of the coupled Bragg-Littrow response, whose detailed shape also depends on finite-stack interference and the Fourier content of the non-sinusoidal profile.

{
The measured reflected first-order diffraction efficiency
was compared with FDTD simulations averaged over
$665\pm5\,\mathrm{nm}$, as detailed in
Appendix~\ref{sec:supp_fdtd_laser}.
The simulations show two peaks at approximately the
same angles as the experiment, although their
efficiencies and shapes differ. These differences
may result from variations in the fabricated geometry
and experimental averaging. The similar peak positions
support the proposed Bragg-Littrow coupling mechanism.
}
\section{Conclusions}

We have demonstrated angular filtering directly in the
reflected first diffraction order of a corrugated
Nb$_2$O$_5$/SiO$_2$ multilayer. Coupled Bragg-Littrow
resonances provide angular and spectral selection,
with measured diffraction efficiencies reaching
approximately $97\%$ and $84\%$ in two angular channels.
The combined analytical and numerical description
connects this response to the redistribution of power
among diffraction orders and to the evolving multilayer
geometry.

The agreement in the angular peak positions supports
the proposed filtering mechanism, while differences
in resonance strengths and profiles indicate the limits
of the present geometrical and material description.
Direct metrology of the final device, together with
numerical modeling based on the measured geometry,
would improve quantitative predictions. Measurements
on additional devices are needed to assess fabrication
reproducibility. The results establish a compact platform
for selecting angular components through a diffracted
output with accompanying wavelength separation.

\begin{acknowledgments}
This work received funding from the Research Council of Lithuania (LMTLT), agreement No. S-LT-TW-24-9. K.S. was supported by the Spanish Ministry of Science, Innovation and Universities (MICINN) under project PID2022-138321NB-C21.
\end{acknowledgments}

\newpage
\bibliographystyle{achemso}
\bibliography{references}

\clearpage
\onecolumngrid
\appendix
\renewcommand{\thefigure}{D\arabic{figure}}
\setcounter{figure}{0}

\section{Derivation of the stationary coupled-wave equations}
\label{app:cmt_derivation}

Starting from the scalar Helmholtz equation,
\begin{equation}
\nabla^2E+k_0^2\varepsilon(\mathbf r)E=0,
\qquad k_0=\frac{2\pi}{\lambda},
\end{equation}
we expand the dielectric function and field as
\begin{equation}
\varepsilon(\mathbf r)=\bar{\varepsilon}
+\sum_{\mathbf G\neq0}\varepsilon_{\mathbf G}
e^{\mathrm{i}\mathbf G\cdot\mathbf r},
\qquad
E(\mathbf r)=\sum_{j=A,B,C,D}
a_j(z)e^{\mathrm{i}\mathbf k_j\cdot\mathbf r}.
\end{equation}
Taking $|\mathbf k_A|^2=k_0^2\bar{\varepsilon}$,
neglecting second derivatives of the slowly varying
envelopes, and retaining the relevant Fourier terms gives
\begin{equation}
2\mathrm{i}k_{jz}\frac{\mathrm{d}a_j}{\mathrm{d}z}
=
\Delta_j a_j
-k_0^2\sum_{\ell\neq j}
\varepsilon_{j\ell}a_\ell
e^{\mathrm{i}\Delta k_{j\ell}z},
\label{eq:app_raw_cmt}
\end{equation}
where $\Delta_j=|\mathbf k_j|^2-|\mathbf k_A|^2$,
$\varepsilon_{j\ell}$ couples wave $\ell$ into wave $j$,
and $\Delta k_{j\ell}$ is the residual longitudinal
phase mismatch.

Applying the phase and flux transformation
\begin{equation}
a_j(z)=
\sqrt{\frac{k_{Az}}{|k_{jz}|}}\,
b_j(z)e^{\mathrm{i}\beta_jz},
\end{equation}
with
$\Delta k_{j\ell}+\beta_\ell-\beta_j=0$,
removes the residual phase factors. Defining
$s_j=\operatorname{sgn}(k_{jz})$, the resulting
coefficients are
\begin{equation}
\delta_j=
\frac{\Delta_j}{2|k_{jz}|}+s_j\beta_j,
\qquad
K_{j\ell}=
-\frac{k_0^2\varepsilon_{j\ell}}
{2\sqrt{|k_{jz}k_{\ell z}|}},
\quad j\neq\ell.
\end{equation}
For a real dielectric function,
$\varepsilon_{\ell j}=\varepsilon_{j\ell}^*$,
so $K=K^\dagger$. The propagation signs give
$\mathcal H=SK$, recovering Eq.~\eqref{eq:cmt}
and the flux-conservation relation stated in the
main text.

\section{Resonance algebra and triple point}

The resonance condition follows directly from Eq.~\eqref{eq:mismatch}:
\begin{equation}
(m_xq_x)^2+(m_zq_z)^2-2\keff(m_xq_x\sin\theta+m_zq_z\cos\theta)=0.
\label{eq:res_app1}
\end{equation}
Substitution of $q_x=2\pi/d_x$, $q_z=2\pi/d_z$, and $\keff=2\pi\neff/\lambda$ gives Eq.~\eqref{eq:lambda_general_alt}. The three special cases are
{
\begin{align}
(0,1):&\quad \lambda_B=2\neff d_z\cos\theta,\\
(1,0):&\quad \lambda_D=2\neff d_x\sin\theta,\\
(1,1):&\quad \lambda_C=\frac{2d_xd_z\neff\left(d_z\sin\theta+d_x\cos\theta\right)}{d_z^2+d_x^2}.
\end{align}
}
The triple crossing is found by setting $\lambda_B=\lambda_D$, which gives $d_z\cos\theta=d_x\sin\theta$ and therefore Eq.~\eqref{eq:triple}. The equality with $\lambda_C$ then follows automatically.

\section{Fourier coefficients of a translated binary stack}

For a binary stack with high-index filling fraction $f=d_H/d_z$, the vertical coefficient is
\begin{equation}
Z_m=\frac{1}{d_z}\int_0^{fd_z}\ee^{-\ii m q_zz}\dd z
=\ee^{-\ii\pi mf}\frac{\sin(\pi mf)}{\pi m},\qquad m\ne0.
\label{eq:Zm_app}
\end{equation}
For $m=0$, $Z_0=f$. The lateral translation coefficient is Eq.~\eqref{eq:Hdef}. Since $H_{m_x,0}=\delta_{m_x,0}$, the translated-stack model has no direct lateral grating harmonic when $m_z=0$.

For the parameters used in Table~\ref{tab:fourier}, $f=77/189=0.407$ and $|Z_1|=0.305$. The dielectric contrast is
\begin{equation}
\eps_H-\eps_L=n_H^2-n_L^2=2.32^2-1.46^2\approx3.25.
\end{equation}
The TE-like coupling estimate follows from Eq.~\eqref{eq:kappa_general}. At fixed $k_z$, ratios of the couplings are therefore well approximated by ratios of $|\eps_{m_x,m_z}|$.

\section{Ideal sinusoidal profile and finite-stack interference}

For comparison, consider an ideal sinusoidal translation
\begin{equation}
h(x)=\frac{h_0}{2}\left[1+\cos(q_xx)\right].
\label{eq:sin_profile_app}
\end{equation}
In this case Eq.~\eqref{eq:Hdef} can be evaluated with the Jacobi-Anger expansion,
\begin{equation}
\exp[-\ii\alpha\cos(q_xx)]=\sum_{p=-\infty}^{\infty}(-\ii)^pJ_p(\alpha)\exp(\ii pq_xx),
\end{equation}
where $\alpha=m_zq_zh_0/2$. Thus
\begin{equation}
H_{m_x,m_z}=\ee^{-\ii m_zq_zh_0/2}(-\ii)^{m_x}J_{m_x}\left(\frac{m_zq_zh_0}{2}\right)
\label{eq:Hsin}
\end{equation}
up to the sign convention for $m_x$. Equation~\eqref{eq:Hsin} again gives $H_{m_x,0}=0$ for $m_x\ne0$.

\begin{figure*}[!h]
\centering
\includegraphics[width=0.85\textwidth]{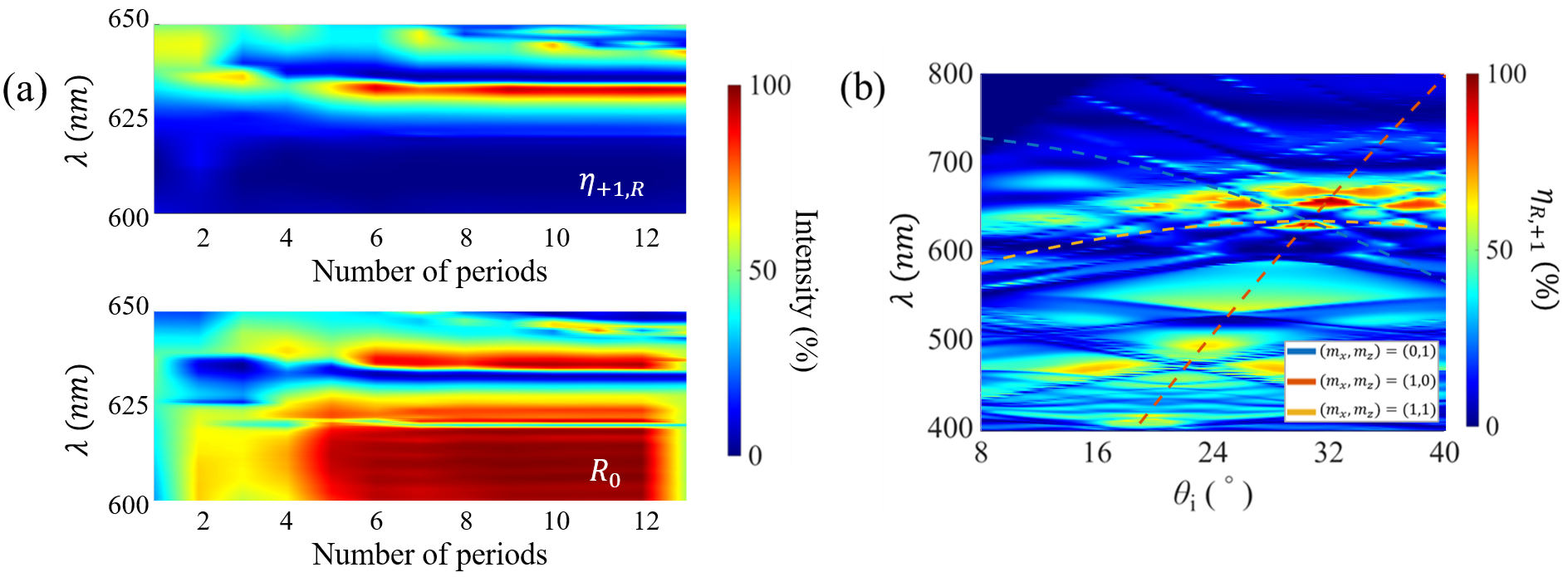}
\caption{Ideal-sinusoidal reference simulation. (a) Diffraction efficiency and reflection spectrum versus number of layers under Littrow condition incidence. (b) Angular-spectral diffraction-efficiency map for a 21-layer sinusoidal structure. Analytical resonance curves are shown for comparison. The stronger regularity of the island compared with the fabricated-profile simulation illustrates the role of profile non-sinusoidality and finite-stack termination.}
\label{fig:app_sinusoidal}
\end{figure*}

The ideal sinusoidal case also emphasizes the importance of finite-stack termination. For $N$ periods, each coupling amplitude is multiplied by a longitudinal structure factor of the form
\begin{equation}
S_N(\delta)=\ee^{\ii(N-1)\delta d_z/2}\frac{\sin(N\delta d_z/2)}{\sin(\delta d_z/2)},
\label{eq:structure_factor}
\end{equation}
where $\delta$ is the residual longitudinal detuning. Depending on whether the stack ends with a full period or an additional half period, this factor changes the phase and amplitude of the reflected and diffracted waves. The alternating maxima and minima in Fig.~\ref{fig:app_sinusoidal} should therefore be interpreted as finite-stack and termination effects, not as a universal parity rule of sinusoidal corrugations.

{
\section{Geometrical characterization}
\label{app:geometry}

The numerical geometry was based on cross-sectional SEM
characterization of a 9-layer structure
[Fig.~\ref{fig:geometry}]. The mean layer thicknesses were
$\SI{76.2}{nm}$ for Nb$_2$O$_5$ and $\SI{112.6}{nm}$
for SiO$_2$. The corrugation amplitude generally decreases
during deposition, while the modulation width increases,
giving an effective divergence angle of
$6.7^\circ\pm1.7^\circ$. The numerical model uses
$\alpha=6.7^\circ$.

The average profile was extrapolated to the final
21-layer structure, comprising ten bilayers and one
additional high-index layer. The final optical sample
was not sectioned for SEM; therefore, the reported
geometrical standard deviations characterize the
9-layer structure. Random roughness and
sample-to-sample variations were not explicitly modeled.
\renewcommand{\thefigure}{E\arabic{figure}}
\setcounter{figure}{0}
\begin{figure*}[t]
\centering
\includegraphics[width=\textwidth]{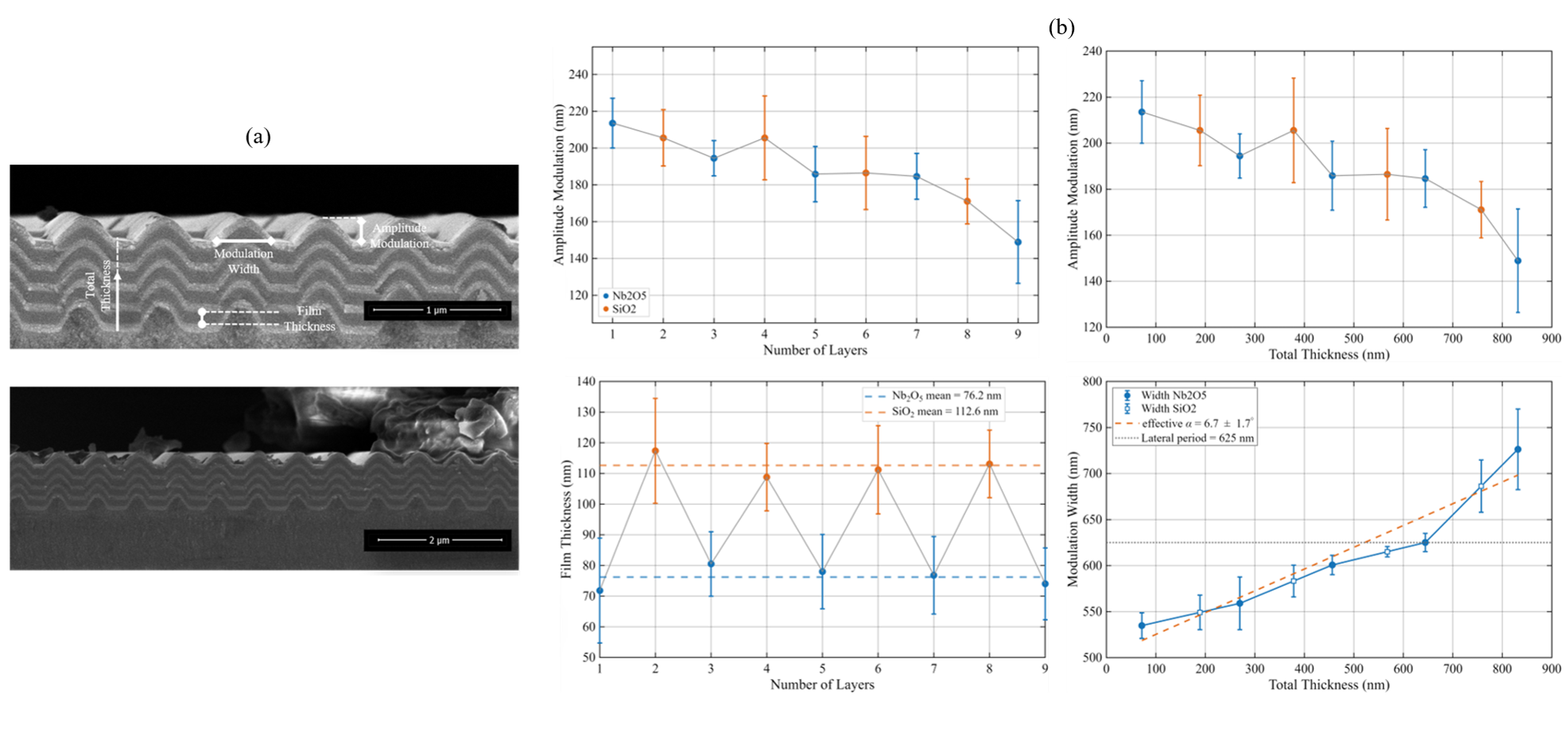}
\caption{Geometrical characterization of the 9-layer
structure. (a) Cross-sectional SEM images and definitions
of the measured quantities. (b) Corrugation amplitude,
individual film thickness, and modulation width during
deposition. Error bars represent standard deviations
from different lateral positions. Dashed lines indicate
mean film thicknesses and the fitted width evolution;
the dotted line marks the transverse period of
$\SI{625}{nm}$.}
\label{fig:geometry}
\end{figure*}

\renewcommand{\thefigure}{F\arabic{figure}}
\setcounter{figure}{0}

\section{FDTD settings and mesh convergence}
\label{app:fdtd_convergence}

The two-dimensional Ansys Lumerical FDTD model uses
Bloch boundaries along the grating direction and
64-layer stretched-coordinate PML boundaries along
the surface-normal direction. The material model uses fixed, real refractive indices $n_H=2.32$ and $n_L=1.46$, evaluated near the target
wavelength of $\SI{633}{nm}$. Consequently, the calculations
neglect material dispersion and absorption across the
simulated spectral range. Simulations use
S-polarized BFAST illumination, an automatic nonuniform
mesh with accuracy 8, conformal variant 2 refinement,
and an automatic shutoff threshold of $10^{-6}$.
Absolute diffraction efficiencies are obtained by
multiplying the grating-order fractions by the total
monitor power normalized to incident power.

The relative spectral $L^2$ difference was calculated as
\begin{equation}
D_{r,s}=100\,
\frac{\left[\sum_i
|\eta_r(\lambda_i)-\eta_s(\lambda_i)|^2\right]^{1/2}}
{\left[\sum_i|\eta_s(\lambda_i)|^2\right]^{1/2}},
\end{equation}
where $r$ denotes the tested mesh accuracy and $s$
the reference accuracy, either 8 or the preceding
accuracy. All spectra were compared at the same
sampled wavelengths.

Figure~\ref{fig:mesh_convergence} compares mesh accuracies
1 to 8 at a fixed external incidence angle of $30.5^\circ$.
The main spectral peak stabilizes at $\SI{635.21}{nm}$
for accuracies 6 to 8. Between accuracies 7 and 8,
the peak efficiency changes by 0.31 percentage points
and the relative spectral $L^2$ difference is approximately
$2.8\%$. The substrate diffraction angle at the peak
stabilizes at $30.66^\circ$. The final angular-spectral maps were calculated over 400 to 800 nm using 401 wavelength points, corresponding to a $\SI{1}{nm}$ interval. External incidence angles ranged from $8^\circ$
to $60^\circ$ using 105 points in $0.5^\circ$ increments.

\begin{figure*}[!h]
\centering
\includegraphics[width=\textwidth]{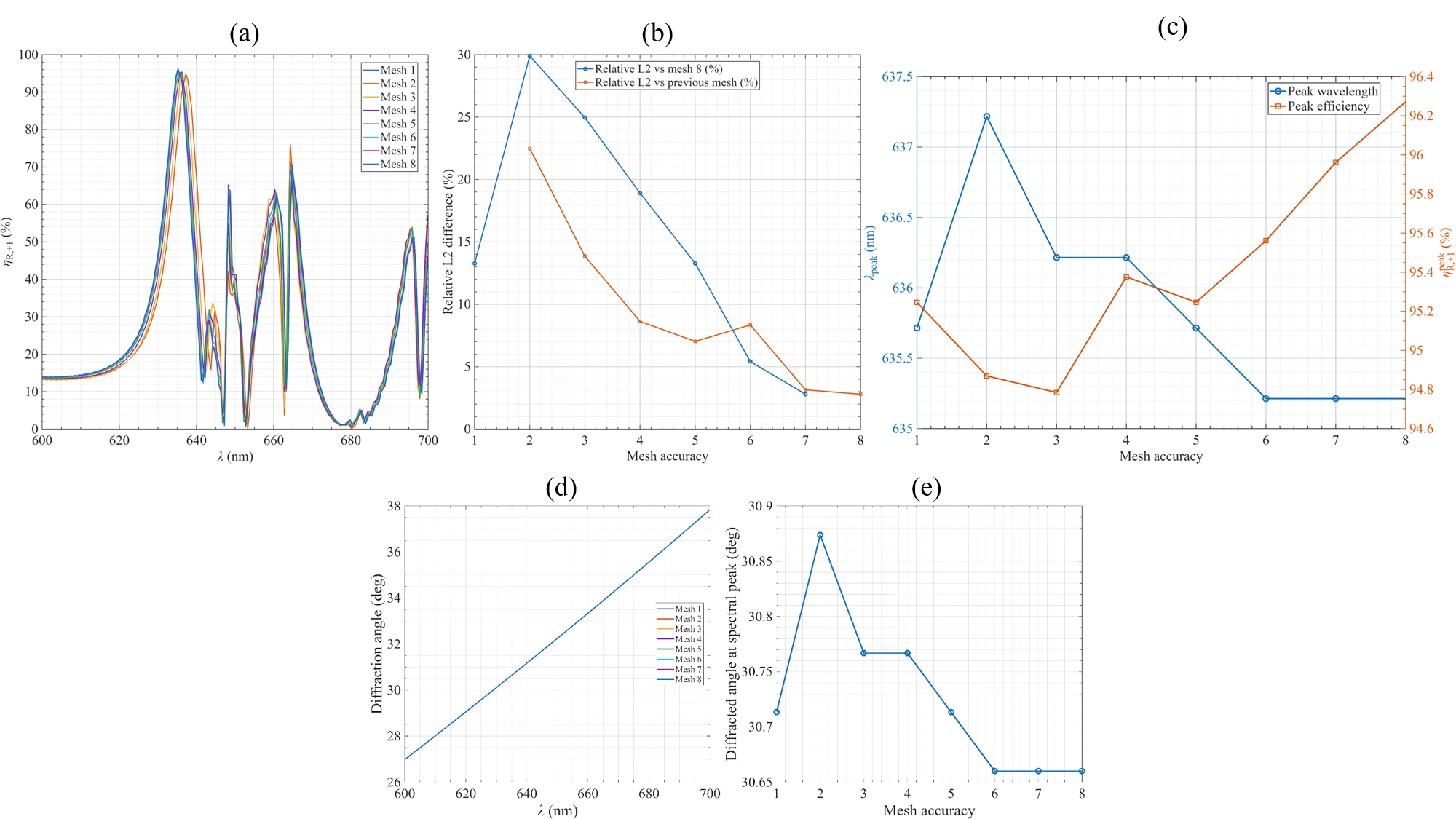}
\caption{Mesh convergence at an external incidence angle
of $30.5^\circ$. (a) Diffraction-efficiency spectra.
(b) Relative spectral $L^2$ differences against mesh
accuracy 8 and the preceding accuracy.
(c) Main peak wavelength and efficiency.
(d) Substrate diffraction angle versus wavelength.
(e) Substrate diffraction angle at the spectral peak.}
\label{fig:mesh_convergence}
\end{figure*}

Thickness sensitivity was evaluated relative to
$d_H=\SI{77}{nm}$ and $d_L=\SI{112}{nm}$.
The correlation maps show partial compensation between
opposite thickness changes. This compensation does not imply unchanged diffraction efficiency, since thickness and profile variations also
modify the coupling between orders.

\begin{figure*}[t]
\centering
\includegraphics[width=0.8\textwidth]{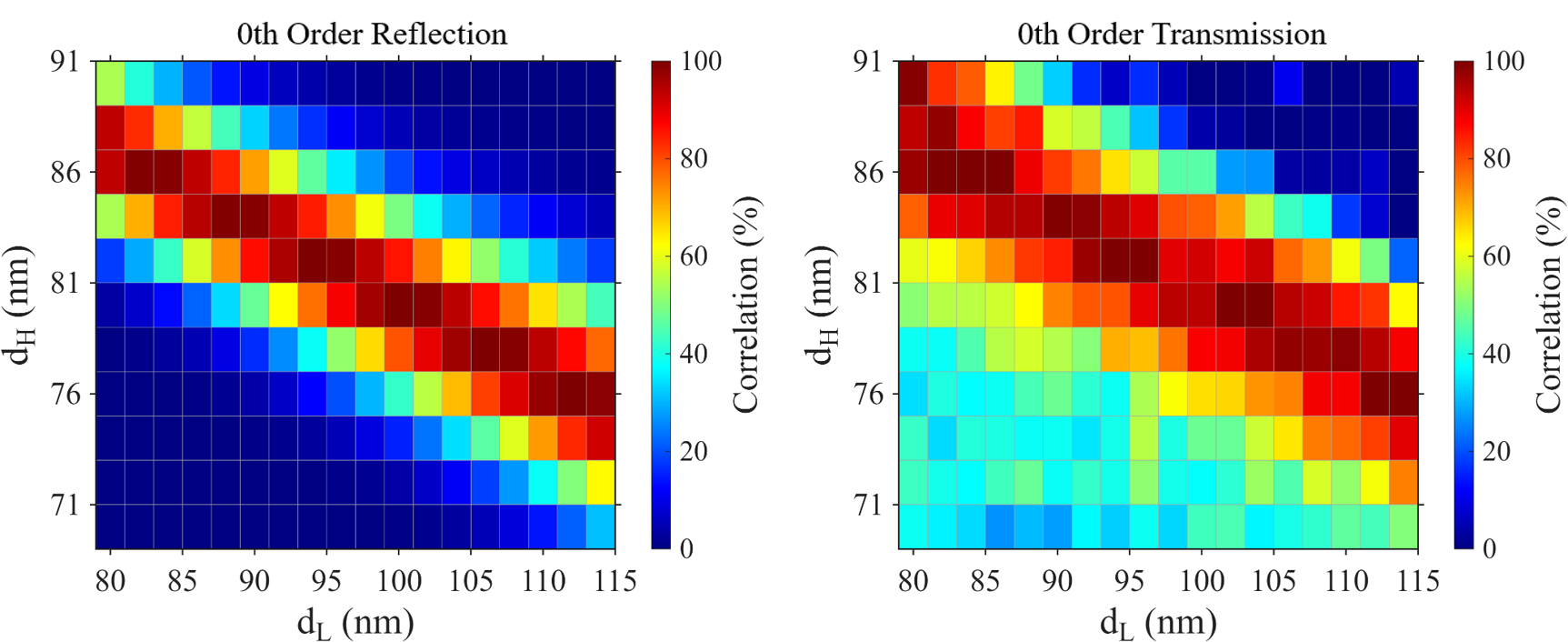}
\caption{Sensitivity to individual film thicknesses.
Correlation of the zeroth-order reflection maps (left)
and transmission maps (right) with reference maps
calculated at $d_H=\SI{77}{nm}$ and $d_L=\SI{112}{nm}$.
The color scale represents map correlation, not
diffraction efficiency.}
\label{fig:thickness_sensitivity}

\end{figure*}
\clearpage
\renewcommand{\thefigure}{G\arabic{figure}}
\setcounter{figure}{0}
\section{Comparison between FDTD Simulations and
Direct Laser Measurements}
\label{sec:supp_fdtd_laser}

The angular dependence of the S-polarized reflected
first-order diffraction efficiency was evaluated by
comparing direct laser measurements with FDTD
simulations. The simulated response was arithmetically
averaged over the wavelength interval from 660 to
670 nm to account for the spectral region surrounding
the experimentally observed resonance.

As shown in Fig.~\ref{fig:supp_fdtd_laser}, the
simulations approximately reproduce the positions
of the two angular maxima near $28^\circ$ and
$32^\circ$. However, the measured efficiencies reach
approximately 97\% and 84\%, respectively, while
the simulated values remain lower. Differences are
also observed in the detailed angular profiles.

These discrepancies may result from differences between the simulated and fabricated geometries. The FDTD model uses a periodically repeated supercell based on the averaged experimental profile, while the fabricated structure contains variations between individual periods. These include differences in layer thickness, corrugation amplitude, profile smoothing, and deposition morphology. Experimental angular and spectral averaging may also affect the measured response. While the overall angular behavior is consistent with Bragg-Littrow coupling, the finer features may arise from finite-stack interference and higher spatial harmonics.

\begin{figure}[h]
\centering
\includegraphics[width=0.5\linewidth]{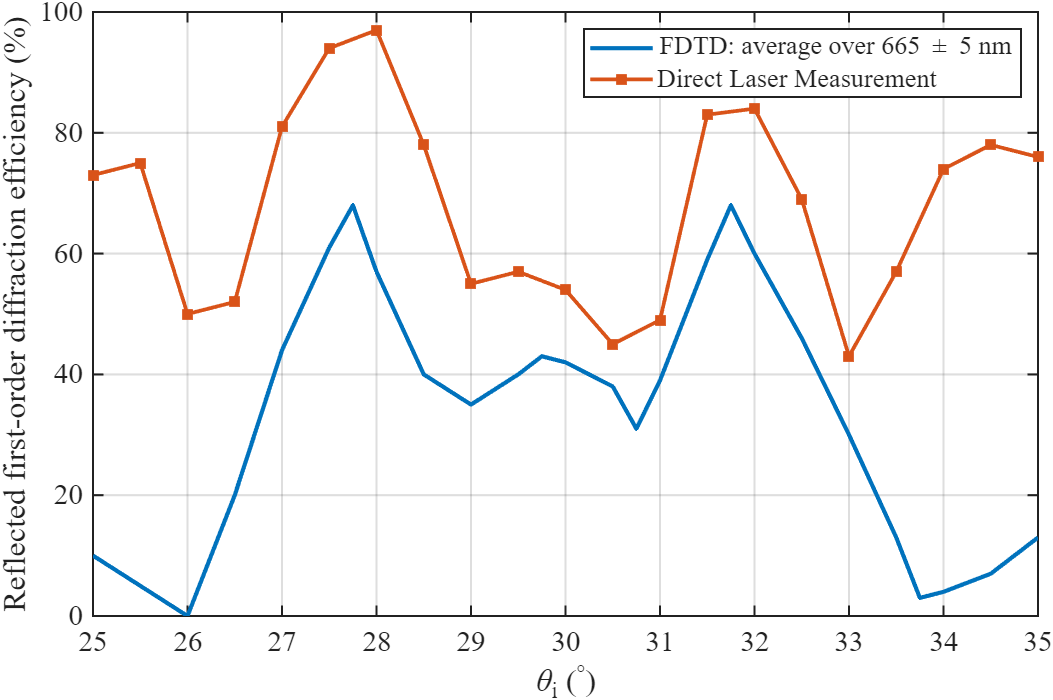}
\caption{Comparison of the S-polarized reflected
first-order diffraction efficiency measured directly
with the laser (orange squares) and calculated by FDTD
(blue line) as a function of external incidence angle.
The simulated response is averaged over
$665\pm5\,\mathrm{nm}$. Both efficiencies are
normalized to incident power.}
\label{fig:supp_fdtd_laser}
\end{figure}
}
\end{document}